\documentclass[a4paper,twocolumn,11pt]{quantumarticle}
\pdfoutput=1
\usepackage[english]{babel}
\usepackage{amsmath}
\usepackage{amssymb}
\usepackage{graphicx}
\usepackage[normalem]{ulem}
\usepackage{float}
\usepackage{xcolor}
\usepackage{tikz}
\usepackage{lipsum}
\usepackage{hyperref}
\usepackage{graphics}
\usepackage{xfrac}
\usepackage{algorithm}
\usepackage{algpseudocode}

\newcommand{\citeasnoun}[1]{Ref.~\cite{#1}}
\newcommand{\figref}[1]{Fig.~\ref{fig:#1}}
\newcommand{\figrefbegin}[1]{Figure~\ref{fig:#1}}
\newcommand{\secref}[1]{Sec.~\ref{sec:#1}}
\renewcommand{\eqref}[1]{Eq.~(\ref{eq:#1})}

\newcommand{\KET}[1]{|\!\left.{#1}\right>}

\newcommand{\Scale}[2][4]{\scalebox{#1}{$#2$}}

\begin{document}
\newcommand{\ket}[1]{\left| #1 \right\rangle}
\newcommand{\bra}[1]{\left\langle #1 \right|}
\newcommand{\kb}[2]{\ket{#1}\!\bra{#2}}

\newcommand{\rt}[1]{\left| #1 \right)}
\newcommand{\lt}[1]{\left( #1 \right|}

\newcommand{\sog}[1]{\left( #1 \right)}
\newcommand{\0}{\left(0\right)}

\newcommand{\cc}{\text{c.c.}}
\newcommand{\hc}{\text{h.c.}}

\newcommand{\lind}{\hat{\mathcal{L}}}
\newcommand{\ro}{\hat{\rho}}

\newcommand{\gab}{\bar{\gamma}}
\newcommand{\GB}{\bar{\Gamma}}

\newcommand{\hf}{\mathbb{A}_{2\times2}}

\newcommand{\ts}{\mspace{1mu}}

\newcommand{\subfig}[1]{
  \begin{subfigure}{0pt}
    \phantomcaption
    \label{#1}
  \end{subfigure}
}

\newcommand{\hcd}{$H_{\text{cd}}$}

\newcommand{\Lfull}{
    \left(\begin{smallmatrix}
    -\tilde{\Gamma}_{1}-i\Delta_{2}&i\frac{\Omega_{1}}{2}&0&0&0&0&-i\frac{\Omega_{2}}{2}&0&i\frac{\Omega_{2}}{2}\\i\frac{\Omega_{1}^{\ast}}{2}&-\tilde{\Gamma}_{2}-i\left(\Delta_{2}-\Delta_{1}\right)&0&0&0&-i\frac{\Omega_{2}}{2}&0&0&0\\0&0&-\tilde{\Gamma}_{1}+i\Delta_{2}&-i\frac{\Omega_{1}^{\ast}}{2}&0&0&i\frac{\Omega_{2}^{\ast}}{2}&0&-i\frac{\Omega_{2}^{\ast}}{2}\\0&0&-i\frac{\Omega_{1}}{2}&-\tilde{\Gamma}_{2}+i\left(\Delta_{2}-\Delta_{1}\right)&i\frac{\Omega_{2}^{\ast}}{2}&0&0&0&0\\0&0&0&\frac{i\Omega_{2}}{2}&-\tilde{\Gamma}_{3}-i\Delta_{1}&0&-i\frac{\Omega_{1}}{2}&i\frac{\Omega_{1}}{2}&0\\0&-i\frac{\Omega_{2}^{\ast}}{2}&0&0&0&-\tilde{\Gamma}_{3}+i\Delta_{1}&i\frac{\Omega_{1}^{\ast}}{2}&-i\frac{\Omega_{1}^{\ast}}{2}&0\\-i\frac{\Omega_{2}^{\ast}}{2}&0&i\frac{\Omega_{2}}{2}&0&-i\frac{\Omega_{1}^{\ast}}{2}&i\frac{\Omega_{1}}{2}&-\kappa_{u}^{(1)}-\kappa_{u}^{(2)}&\kappa_{d}^{(1)}&\kappa_{d}^{(2)}\\0&0&0&0&i\frac{\Omega_{1}^{\ast}}{2}&-i\frac{\Omega_{1}}{2}&\kappa_{u}^{(1)}&-\kappa_{d}^{(1)}&0\\i\frac{\Omega_{2}^{\ast}}{2}&0&-i\frac{\Omega_{2}}{2}&0&0&0&\kappa_{u}^{(2)}&0&-\kappa_{d}^{(2)}
    \end{smallmatrix}\right)}

\newcommand{\Mfull}{
    \begin{pmatrix}
    -\tilde{\Gamma}_{3}&-\Delta_{1}&\text{Im}(\Omega_{1})&0&0&0&-\frac{\text{Im}(\Omega_{2})}{2}&-\frac{\text{Re}(\Omega_{2})}{2}\\\Delta_{1}&-\tilde{\Gamma}_{3}&\text{Re}(\Omega_{1})&0&0&0&-\frac{\text{Re}(\Omega_{2})}{2}&\frac{\text{Im}(\Omega_{2})}{2}\\-\text{Im}(\Omega_{1})&-\text{Re}(\Omega_{1})&-\frac{5\kappa}{2}&-\frac{\sqrt{3}\kappa}{2}&-\frac{\text{Im}(\Omega_{2})}{2}&-\frac{\text{Re}(\Omega_{2})}{2}&0&0\\0&0&-\frac{\sqrt{3}\kappa}{2}&-\frac{3\kappa}{2}&-\frac{\sqrt{3}\text{Im}(\Omega_{2})}{2}&-\frac{\sqrt{3}\text{Re}(\Omega_{2})}{2}&0&0\\0&0&\frac{\text{Im}(\Omega_{2})}{2}&\frac{\sqrt{3}\text{Im}(\Omega_{2})}{2}&-\tilde{\Gamma}_{1}&-\Delta_{2}&-\frac{\text{Im}(\Omega_{1})}{2}&\frac{\text{Re}(\Omega_{1})}{2}\\0&0&\frac{\text{Re}(\Omega_{2})}{2}&\frac{\sqrt{3}\text{Re}(\Omega_{2})}{2}&\Delta_{2}&-\tilde{\Gamma}_{1}&-\frac{\text{Re}(\Omega_{1})}{2}&-\frac{\text{Im}(\Omega_{1})}{2}\\\frac{\text{Im}(\Omega_{2})}{2}&\frac{\text{Re}(\Omega_{2})}{2}&0&0&\frac{\text{Im}(\Omega_{1})}{2}&\frac{\text{Re}(\Omega_{1})}{2}&-\tilde{\Gamma}_{2}&\Delta_{1}-\Delta_{2}\\\frac{\text{Re}(\Omega_{2})}{2}&-\frac{\text{Im}(\Omega_{2})}{2}&0&0&-\frac{\text{Re}(\Omega_{1})}{2}&\frac{\text{Im}(\Omega_{1})}{2}&-\Delta_{1}+\Delta_{2}&-\tilde{\Gamma}_{2}
    \end{pmatrix}}

\newcommand{\Lblocks}{
\sbox0{$\begin{matrix}1&2\\0&1\end{matrix}$}
\sbox1{$\begin{matrix}1&2&1&1\\1&2&1&1\\1&2&1&1\\1&2&1&1\end{matrix}$}
\left(
\begin{array}{c|c|c}
\vphantom{\usebox{0}}\makebox[\wd0][c]{\large \ensuremath{\mathbf{A}_{2\times 2}}} &
\vphantom{\usebox{0}}\makebox[\wd0][c]{\large \ensuremath{\mathbf{0}}} &
\multirow{3}{*}{\makebox[\wd1][c]{\large \ensuremath{\mathbf{V}}}}
\\
\cline{1-2}
\vphantom{\usebox{0}}\makebox[\wd0][c]{\large \ensuremath{\mathbf{0}}} &
\vphantom{\usebox{0}}\makebox[\wd0][c]{\large \ensuremath{\mathbf{A}^{\ast}_{2\times 2}}} &
\\
\hline
\multicolumn{2}{c|}{\vphantom{\usebox{1}}\makebox[2\wd0][c]{\large \ensuremath{-\mathbf{V}^\dagger}}} &
\vphantom{\usebox{1}}\makebox[\wd1][c]{\large \ensuremath{\mathbf{B}_{5\times 5}}}
\end{array}
\right)
}
\title{Optimizing Topological  Mode Transfer in  NV Centers with Exceptional Points}

\author{S. Oz}
\affiliation{The Racah Institute  of  Physics, The Hebrew University of Jerusalem, Jerusalem 9190401, Israel}
\author{A. Pick}
\affiliation{Institute of Applied Physics, The Hebrew University of Jerusalem, Jerusalem 9190401, Israel}
\email{adi.pick@mail.huji.ac.il}


\maketitle

\begin{abstract}
Open quantum systems can have exceptional points (EPs) in their eigenvalue spectrum, where multiple eigenmodes coalesce. Since  EPs are branch points in the instantaneous eigenvalue spectrum, dynamically encircling them in parameter space can lead to eigenstate swapping or returning to the initial eigenstate—depending on the initial state and encirclement chirality.  We refer to this class of dynamical state transformations as topological mode transfer (TMT). Although TMT enables, in principle, rapid and robust quantum logic operations, achieving high-fidelity implementations in Lindbladian systems remains challenging due to the inherent trade-off between adiabatic tracking and coherence loss near EPs. Here, we present a feasible route towards implementing TMT in nitrogen-vacancy (NV) centers. First, we elucidate the formation mechanism of isolated EPs, which extends beyond NV centers to three-level Lindbladian systems. Next, we present two optimization methods for achieving high-fidelity TMT: \emph{(i)}  analytic shortcut-to-adiabaticity solutions via  the transitionless-driving method, where we discuss the interplay between protocol duration and power requirements; and  \emph{(ii)}  quantum optimal control algorithms to search for pulses that optimize final TMT outcomes with continuous tracking of instantaneous eigenstates, analyzing how varying the cost-function weights balances fidelity against robustness. Altogether, our results elevate TMT into a high-fidelity, topologically robust building block for quantum computation and sensing.
\end{abstract}

\section{Introduction}

Open quantum systems can have exceptional points (EPs)---special degeneracies where multiple eigenmodes of the system coalesce, both in their energy and  and wavefunction~\cite{kato1966perturbation,moiseyev_nonHermitianQM,heiss2012physics}.  The coalescence of two modes creates a square root singularity in the eigenvalue spectrum, making it a multivariate function of the system's parameters. This property has  far reaching implications for systems evolving under  cyclic adiabatic parameter variation.  In contrast to Hermitian systems, where a system initialized in an eigenstate returns to the initial  state up to a phase factor at the end of the cycle, in a non-Hermitian system, the instantaneous eigenstate swaps when the cycle encircles an EP; Moreover, the  adiabatic tracking condition depends on the initial point along the cycle, the initial eigenstate, and the cycle  direction. 

In systems with parity-time ($\mathcal{PT}$) symmetry, several scenarios have been identified:  Starting from initial parameters in the symmetric phase can result in  chiral mode transfer (CMT),  where the least decaying eigenstate evolves adiabatically while the most decaying eigenstate undergoes a diabatic jump; The final state in CMT   depends solely on the loop direction~\cite{BerryUzdin2011,doppler2016dynamically}. 
In contrast, when starting in the symmetry-broken phase,  
the output state is always the least decaying mode, regardless of the initial state or cycle direction~\cite{zhang2018dynamically}. We refer to this class of dynamical state transformations induced by cyclic encirclement of an EP as topological mode transfer (TMT). TMT was experimentally demonstrated in microwave waveguides~\cite{doppler2016dynamically},  optomechanics~\cite{xu2016topological}, and several additional systems~\cite{yoon2018time,nasari2022observation,li2020hamiltonian}. Promising applications of TMT for quantum information processing were proposed, including  chiral qubit reset~\cite{abbasi2022topological}, quantum-state purification~\cite{gao2025photonic}, and rapid generation of entanglement~\cite{li2023speeding}. These results motivate the development of TMT-based protocols for robust quantum control as a timely goal.

Many qubit systems are modeled by Lindblad master equations, which describe the density matrix evolution in a Markovian environment~\cite{carmichael1993open}. This dynamics is driven by the Liouvillian superoperator $\hat{\mathcal{L}}$, whose eigenoperators determine both the stationary steady state and the transient decay channels of the system.  When quantum jumps can be neglected or eliminated via post-selection, the open-system dynamics simplifies to an effective non-Hermitian Hamiltonian (NHH) framework. Unlike the Liouvillian, which operates on density matrices, the NHH acts directly on pure state vectors in Hilbert space, which are easier to analyze and control~\cite{moiseyev_nonHermitianQM}. Consequently, most realizations of TMT have focused on NHH models~\cite{doppler2016dynamically,xu2016topological,hassan2017dynamically,yoon2018time,zhang2018dynamically,zhang2019dynamically}. Following recent proof-of-principle demonstrations of TMT in quantum computation platforms~\cite{naghiloo2019quantum,abbasi2022topological,chen2021quantum,chen2022decoherence}, we present here tools for the analysis and optimization of TMT in Lindbladian systems.  

\begin{figure*}[t]
\includegraphics[width=\textwidth]{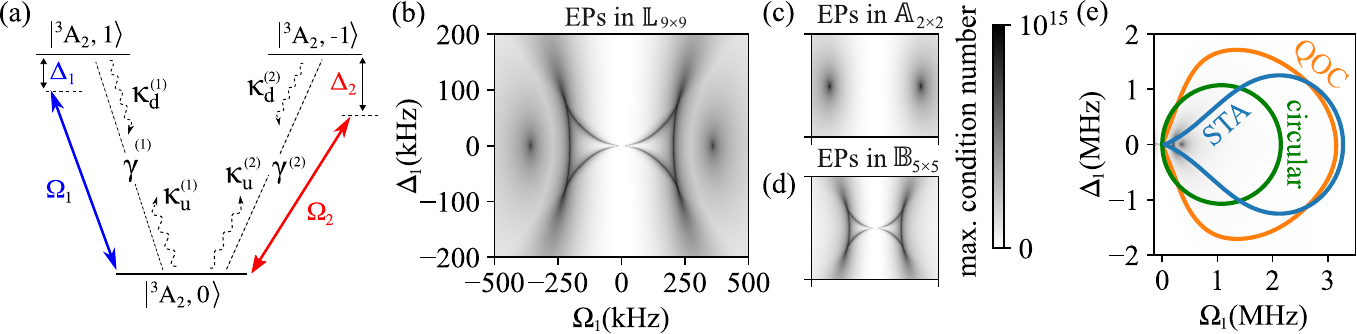}
\caption{(a) Ground  states of the NV$^{-}$ center driven by microwave fields, with Rabi frequencies $\Omega_{1,2}$ and detunings $\Delta_{1,2}$, subject to incoherent transitions, including thermal decay ($\kappa_d^{(1,2)}$), excitation ($ \kappa_d^{(1,2)}$), and dephasing ($\gamma^{(1,2)}$). (b) Maximum condition number of the Liouvillian matrix $\mathbb{L}$  [obtained from \eqref{Lindblad}] versus drive parameters ($\Omega_1, \Delta_1$), with black marking the divergence at the EP.  (c,d) Condition number of sub-blocks of the Lindbladian, $\mathbb{L}_{2\times2}$ and $\hat{B}_{5\times5}$, defined in \eqref{H_eff} and \eqref{matrix_sub_B} respectively. (e) Three cycles around the isolated EP from (b): unoptimized circular (green), optimized with quantum optimal control (orange), and  with shortcuts to adiabaticity (blue).}
   \label{fig:Fig1}
 \end{figure*}
 
Achieving high-fidelity TMT  is   challenging as it involves commensuration apparently contradictory requirements.  For instance, while  increasing the protocol duration reduces diabatic errors, it  inevitably increases the decoherence. Alternatively,   decreasing diabatic errors by  increasing the input power leads to suppression of diabatic jumps, which are essential in CMT. Finally, increasing the power is limited by practical constraints.  Finding an optimal tradeoff between these constraints calls for   sophisticated  pulse optimization  methods.

Before presenting our optimization approach, we survey recent work on TMT optimization. Existing approaches seek to improve TMT performance either by optimizing  adiabatic eigenstate tracking or by engineering controls that oppose diabatic transitions. Within the first category, Pontryagin’s principle has been used to identify parameter trajectories that balance fidelity and input power~\cite{lewalle2023pontryagin}, while a geometric approach based on mapping trajectories to the Riemann sphere revealed that paths passing through the north pole are less susceptible to loss and can achieve near-unit-fidelity TMT~\cite{li2022riemann}. A related direction exploits a novel class of EPs with linear dispersion, known as Dirac-EPs, which are particularly attractive for TMT because they occur at real frequencies~\cite{wu2025experimental}. Complementary strategies focus on modifying the dynamics through counter-adiabatic driving~\cite{Berry_STA} and extensions of shortcut-to-adiabaticity (STA) techniques  to NHHs and Liouvillians~\cite{guerin2002optimization}. More recently, extensions of the chopped random basis (CRAB) optimal control method for adiabatic trajectory following~\cite{turyansky2026pulse} have been proposed and may be equally applicable to TMT.  In this work, we combine numerical pulse optimization and STA to optimize TMT in nitrogen-vacancy (NV) centers in diamond.

The paper is structured as follows. We begin by presenting  the model system in \secref{Model}, and explain how to find  EPs in the  Liouvillian spectrum to realize TMT.  Then, in \secref{CMT-optimization}, we present our QOC approach for finding robust controls for TMT  by minimizing a multiobjective cost function. In \secref{QOC-results},  we apply QOC to optimize TMT in NVs.  Finally, in~\secref{broken-phase}, we present analytic transitionless-driving controls for perfect adiabatic adherence in TMT  and present numerical simulations of the resulting controls. We conclude by discussing experimental imperfections and  future  applications of our theory  in  \secref{discussion}. 

\section{Effective model{\label{sec:Model}} }

\subsection{Isolated EPs in the NV Lindbladian}
 
TMT protocols rely on partial adiabatic tracking of  eigenstates, which requires the existence of an energy gap. In two-level Lindbladian systems the exceptional degeneracies are not isolates, and form a bowtie shape of second-order EP curves that intersect at third-order EPs~\cite{Kosloff_param_estimation}. In order to realize TMT, one must  find EPs that are encircled by loops that do not cross other degeneracies (gap-closing points) along the trajectory. We call such points \emph{isolated EPs}.  

To realize TMT, we follow the approach of~\cite{pick2019robust} and find isolated EPs in the Lindbladian of three-level system.  We consider the ground  triplet states of the negatively charged NV center with transitions driven by two microwave fields as shown schematically in~\figref{Fig1}. The dynamics is governed by the Lindblad master equation:
\begin{gather}
    \Scale[0.9]{\frac{d\rho}{dt}
= \hat{\mathcal{L}} [\rho]
:= -\frac{i}{\hbar}[\hat{H}, \rho]
+ \sum_{k}\Gamma_{k}\!\left(
\hat{L}_{k}\rho\hat{L}_{k}^{\dagger}
- \tfrac{1}{2}\{\hat{L}_{k}^{\dagger}\hat{L}_{k}, \rho\}
\right).}
\label{eq:Lindblad}
\end{gather}
The Hamiltonian describes the NV$^{-}$ electronic spin and its interaction with the driving fields:
\begin{equation}
    H = H_{\text{NV}}+H_\text{drive}.
\end{equation}
Transitions between the ground and excited states of the electronic $V$-level system are driven by microwave fields with Rabi amplitudes $\Omega_{1,2}$, detunings $\Delta_{1,2}$ and circular  polarization $\sigma_\pm$. The sum in \eqref{Lindblad} represents interactions of the NV with its Markovian environment, which  induce  incoherent processes  including  dephasing of the excited states at a rate $\gamma^{(\pm)}$ and upward and downward thermal transitions at rates $\kappa_u^{(\pm)}$ and $\kappa_d^{(\pm)}$ respectively. We denote the jump operators and rate by $\hat{L}_k$ and $\Gamma_k$ respectively. The interactions are shown  in the figure and  written explicitly in the appendix, \secref{model},  \eqref{jumps}. 

To obtain the eigenvalue spectrum of the Liouvillian $\hat{\mathcal{L}}$, we vectorize the density matrix $\rho$ and rewrite the Lindblad master equation \eqref{Lindblad}, obtaining the matrix Liouvillian $\mathbb{L}$  (see Appendix, \secref{model}, \eqref{lindbladian_vec}). We compute the eigenvalues $\lambda_i$ along with their corresponding left and right eigenvectors, $\vec{v}_i^L$ and $\vec{v}_i^R$, of the matrix $\mathbb{L}$, and evaluate the maximal condition number, $\max_i \kappa(\lambda_i)$, defined for each eigenvalue as
\begin{equation}
    \kappa(\lambda_i)\equiv \frac{\Vert \vec{v}_i^L\Vert_2 \Vert \vec{v}_i^R\Vert_2}{\left(\vec{v}_i^L,\vec{v}_i^R\right)},
\end{equation}
where $\Vert\cdot\Vert_2$ denotes the Euclidean norm and $\left(\vec{v}_i^L,\vec{v}_i^R\right)\!\equiv\! (\vec{v}_i^L)^T\vec{v}_i^R$ the unconjugated inner product~\cite{moiseyev_nonHermitianQM}. Since the unconjugated inner product vanishes at an EP, $\kappa(\lambda_i)$ diverges, making the maximal condition number a direct indicator of EP locations. Consequently, EPs appear as dark regions in \figref{Fig1}(b).

\subsection{Block structure  of the Liouvillian}

The  eigenvalue spectrum of the  three-level Liouvillian matrix consists of nine interlaced Riemann sheets, corresponding to $\lambda_1,\dots,\lambda_9$. However, when one of the microwave fields is weak compared to the other ($\Omega_2\ll \Omega_1$), the equations of motion simplify significantly. 
We show in the appendix (\secref{NV-EPs}) that the Liouvillian decomposes into weakly coupled  block matrices, $\mathbb{A}_{2\times2}$, $\mathbb{A}_{2\times2}^*$, and $\mathbb{B}_{5\times5}$ [\eqref{matrix_sub_B}], representing the dynamics in weakly coupled subspaces.  We analyze the validity regime of this decomposition using perturbation theory in  the appendix [\secref{perturbation}]. Dynamics in the subspace spanned by the  strongly driven levels,  ($\KET{^3A_2,0}$ and $\KET{^3A_2,1}$), forms the  bow-tie  of second-order EP lines that terminate at third-order EPs, similar to~\cite{Kosloff_param_estimation}, \figref{Fig1}(d).   Weak coupling to the $\KET{^3A_2,-1}$ state contributes a pair of isolated EPs, \figref{Fig1}(c).

We show in the appendix [\secref{NV-EPs}, \eqref{blocks}] that the block matrix representing the dynamics in the subspace spanned by  density matrix components $\rho_{0,-1}$ and $\rho_{1,-1}$  takes the form  
\begin{align}
    \mathbb{A}_{2\times2}=-i\left(\begin{array}{cc}
\tfrac{\Delta_{1}}{2}-i\tfrac{\tilde{\Gamma}_{2}-\tilde{\Gamma}_{1}}{2} & \frac{\Omega_{1}}{2}\\
\frac{\Omega_{1}^{\ast}}{2} & -\tfrac{\Delta_{1}}{2}+i\tfrac{\tilde{\Gamma}_{2}-\tilde{\Gamma}_{1}}{2} 
\end{array}\right),
\label{eq:H_eff}
\end{align}
 with  effective decay rates given by
\begin{gather}
        \begin{split}
        \tilde{\Gamma}_{1}&\equiv\tfrac{1}{2}\left(\gamma^{(+)}+4\gamma^{(-)}+\kappa_{u}^{(+)}+\kappa_{u}^{(-)}+\kappa_{d}^{(-)}\right),\\
        \tilde{\Gamma}_{2}&\equiv\tfrac{1}{2}\left(\gamma^{(+)}+\gamma^{(-)}+\kappa_{d}^{(+)}+\kappa_{d}^{(-)}\right).
    \end{split}
    \label{eq:decay-rates}
\end{gather}
The operator $\mathbb{A}_{2\times2}$  has an isolated EP at 
\begin{equation}
(\Omega_{1},\Delta_{1})_{\mathrm{EP}} = (\pm\GB,0)
 \end{equation}
where $\GB = \tilde{\Gamma}_1 - \tilde{\Gamma}_2$.  

While TMT stems from the isolated EPs in $\mathbb{A}_{2\times2}$, our protocol operates on a full three-level system governed by $\hat{\mathcal{L}}$. Specifically, we initialize and control the full three-level dynamics so that the state vector in the coherence subspace undergoes TMT. To initialize the protocol, we find pure states of the three-level system, $\rho_\pm = \ket{\psi_\pm}\bra{\psi_\pm}$, whose coherence matrix elements $\rho_{0,-1}$ and $\rho_{1,-1}$ match the components of the  eigenvectors $\ket{v^R_\pm}$ of $\mathbb{A}_{2\times2}$. We show in \secref{sup_pure_state} that such pure states take the form
\begin{align}
\ket{\psi_+}&=\frac{1}{\sqrt{2}}\left(\tfrac{\Delta_{\mathrm{eff}}\ket{0}-\Omega_{1}^{\ast}\ket{1}}{\sqrt{\left|\Omega_{1}\right|^{2}+\left|\Delta_{\mathrm{eff}}\right|^{2}}}+e^{i\theta}\ket{-1}\right),\nonumber\\
    \ket{\psi_-}&=\frac{1}{\sqrt{2}}\left(\tfrac{\Omega_{1}\ket{0}+\Delta_{\mathrm{eff}}\ket{1}}{\sqrt{\left|\Omega_{1}\right|^{2}+\left|\Delta_{\mathrm{eff}}\right|^{2}}}+e^{i\theta}\ket{-1}\right),
    \label{eq:analytical_pure}
    \end{align}
where  $\theta$ is real and arbitrary while $\Delta_{\mathrm{eff}}$ is 
\begin{gather}
    \Delta_{\mathrm{eff}}\equiv\Delta_{1}-i\bar{\Gamma}+\sqrt{\left|\Omega_{1}\right|^{2}+\left(\Delta_{1}-i\bar{\Gamma}\right)^{2}}.
\end{gather}
The time dependence of $\Omega_1, \Delta_1$ and $\KET{\psi_\pm}$ is omitted here for the ease of notation.  In the following sections, we use $\ket{\psi_\pm(0)}$ as initial states for TMT. 

\begin{figure*}[t]
\includegraphics[width=\textwidth]{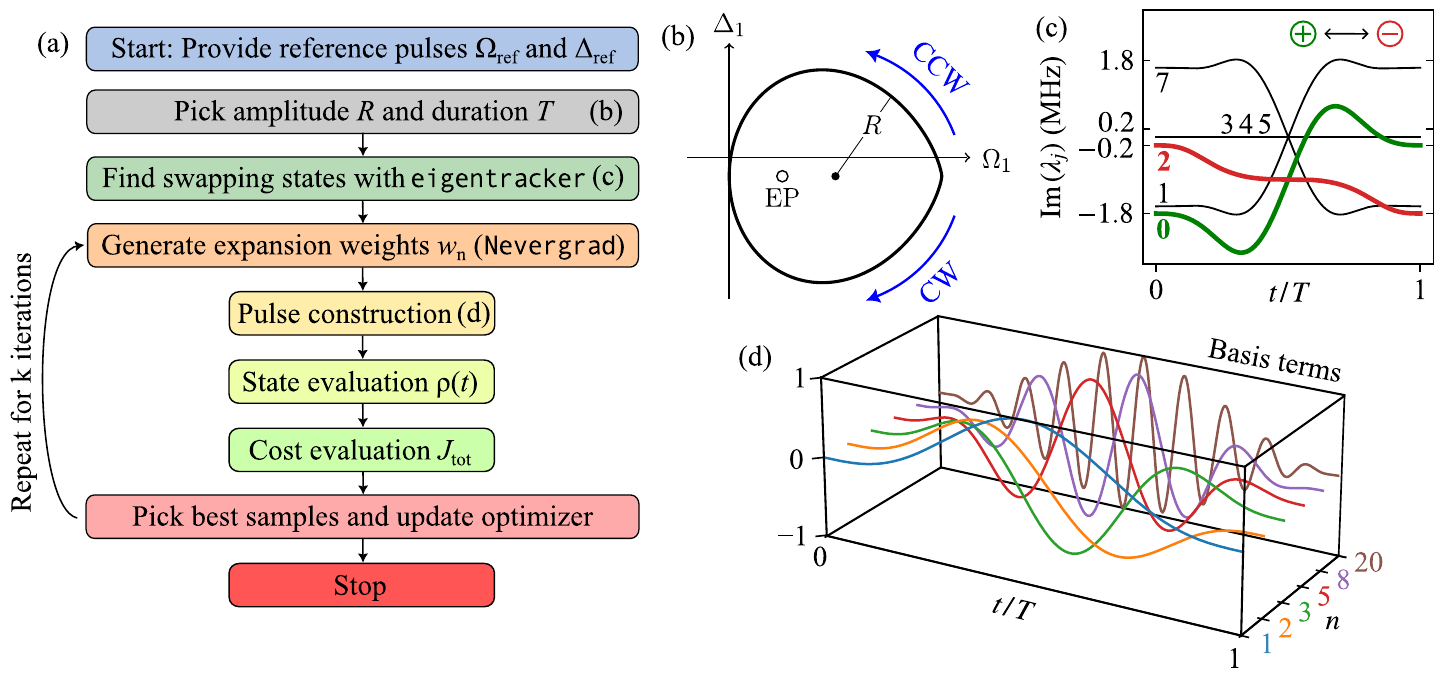}
\caption{
(a) Flow chart of our optimization method. (b) The reference pulses ($\Omega_1,\Delta_1$)  form cycles around an isolated EP, characterized by the cycle radius $R$, protocol duration $T$ and  envelope function $s(t)$ [\eqref{QOC-pulses}]. (c) We  identify the swapping eigenvalues using the algorithm from \secref{eig_code}.  Examining the Riemann-sheet topology near the isolated EP, it is evident that modes  $\lambda_0$ and $\lambda_2$ swap. (d) We expand the correction to the reference pulses from (b) using a basis of sine functions [\eqref{QOC_expansion}].
}
   \label{fig:flow-chart}
 \end{figure*}

\subsection{Mode swapping and adiabatic coefficients}

When a parameter loop  encircles an EP, the instantaneous right  eigenstates of $\mathbb{A}_{2\times2}(t)$ at the start and end points  swap:
\begin{equation}
\KET{v^R_+(T)} = \KET{v^R_-(0)}\,\,,\,\, \KET{v^R_-(T)} = \KET{v^R_+(0)}.
\label{eq:SWAP-condition}
\end{equation}
If the system tracks the instantaneous state, then the dynamical state of the system swaps as well.  To analyze TMT, it is convenient to expand the dynamical state, $\KET{\Psi_\pm(t)}$, in the basis of instantaneous right eigenstates of $\mathbb{A}_{2\times2}$:
\begin{subequations}
    \begin{align}
   \label{eq:psi_plus}
        \KET{\Psi_{+}(t)} &= a_{+}(t)\KET{v^R_{+}(t)} + b_{+}(t)\KET{v^R_{-}(t)}, \\
        \label{eq:psi_minus}
        \KET{\Psi_{-}(t)} &= a_{-}(t)\KET{v^R_{+}(t)} + b_{-}(t)\KET{v^R_{-}(t)}.
    \end{align}
    \label{eq:psi_plus_minus}
\end{subequations}
\hspace{-4pt}where $\KET{\Psi_\pm(t)}$ denotes  the wavefunction of a system initialized in 
$\KET{v^R_{\pm}(0)}$.  The coefficients $a_{\pm}(t)$ and $b_\pm(t)$ are called \textit{adiabatic coefficients}, with initial conditions\cite{berry2011slow}: 
\begin{equation}
a_{+}(0) = 1,  b_{+}(0) = 0,   a_{-}(0) = 0, b_{-}(0) = 1.
\end{equation} 
Since the magnitude of  adiabatic  coefficients, $|a_{\pm}(t)|$ and $|b_{\pm}(t)|$,  can change  either  due to the imaginary component of the  eigenvalues associated with gain and loss or due to diabatic transitions between eigenstates, it is convenient  to introduce the normalized adiabatic coefficients, that quantify diabatic variations  \cite{berry2011slow}:
\begin{equation}    \tilde{a}_{\pm}\equiv\tfrac{a_{\pm}}{\sqrt{\left|a_{\pm}\right|^{2}+\left|b_{\pm}\right|^{2}}}\quad,\quad\tilde{b}_{\pm}\equiv\tfrac{b_{\pm}}{\sqrt{\left|a_{\pm}\right|^{2}+\left|b_{\pm}\right|^{2}}}.
\label{eq:normalized_coeffs}
\end{equation}

Under eigenstate tracking, the normalized coefficients remain constant throughout the dynamics, e.g., $|\tilde{a}_+(t)|\approx1$ etc. However, in chiral mode transfer (CMT), clockwise ($\text{CW}$) cycles trace $\vert{}\Psi_+\rangle$ adiabatically while $\vert{}\Psi_-\rangle$ undergoes a diabatic jump. Conversely, counter-clockwise ($\text{CCW}$) cycles trace $\vert{}\Psi_-\rangle$ adiabatically while $\vert{}\Psi_+\rangle$ undergoes a jump. Hence,  the desired final coefficients depend only on the loop direction: 
\begin{align}
\text{CW:}  &\quad \tilde{a}_\pm(T) = 1, \quad \tilde{b}_\pm(T) = 0, \nonumber \\
\text{CCW:} &\quad \tilde{a}_\pm(T) = 0, \quad \tilde{b}_\pm(T) = 1.
\label{eq:CMT-coeffs}
\end{align}
In general TMT phenomena,  some of the modes evolve adiabatically while others undergo diabatic jumps in a direction-dependent manner. We will incorporate these requirements into our optimization tools in \secref{QOC-results}.

Having identified isolated EPs,  parameter cycles that encircle the EPs, and  initial pure  states whose coherence vectors coincide with the swapping instantaneous eigenstates of $\mathbb{A}_{2\times2}$ , we proceed  to present optimization methods for  TMT.

\section{Optimization  of TMT via QOC{\label{sec:CMT-optimization}}}

\subsection{QOC optimization method{\label{sec:CMT-optimization}}}

Our optimization strategy is illustrated  in the flow chat~(\figref{flow-chart}) and explained below. We start by finding a  reasonable initial cycle $(\Omega_\text{ref}(t),\Delta_\text{ref}(t))$ around the EP. Then, we compute instantaneous eigenstates of the Liouvillian matrix  and identify the states that coalesce at the EP. We need this information in order to enforce the adiabatic eigenstate tracking constraint in the cost function. Then, we find optimal pulses using a chopped random basis (CRAB)-like quantum optimal control algorithm~\cite{caneva2011chopped,CRAB_decade}. We expand the  correction to the reference pulses and search for optimal expansion coefficients using the covariance matrix adaptation evolution strategy (CMA-ES) algorithm~\cite{hansen2001completely} --- a state-of-the-art, derivative-free, evolutionary algorithm, especially suitable for non-linear and non-convex optimization problems. Details regarding the chosen reference pulses, basis expansion functions, and cost functions are provided below.

We consider  reference pulses  of the form
\begin{subequations}
\begin{align}
        \Omega_\text{ref}(t)
        &=
        2R-R\,s(t)\left[1-\cos\!\left(\tfrac{2\pi t}{T}\right)\right], \\
        \Delta_\text{ref}(t)
        &=
        -\tfrac{8R}{3\sqrt{3}}\,s(t)\sin\!\left(\tfrac{2\pi t}{T}\right),
    \end{align}
    \label{eq:QOC-pulses}
\end{subequations}
where $s(t)=\sin^{2}\!\left(\tfrac{\pi t}{T}\right)$ is an envelope that vanishes at the start and end of the protocol\footnote{The multiplicative factor of  $8/(3\sqrt{3})$ compensates for the envelope-induced reduction of the peak of $s(t)\sin(2\pi t/T)$, whose maximum is $3\sqrt{3}/8$, so that the detuning reference pulse has scale $R$. No analogous factor is needed for the Rabi-amplitude reference pulse.}. Note that the cycle in \figref{flow-chart}(b) has a drop-like shape, rather than an ellipse, due to the envelope function $s(t)$ multiplying the ellipse axes. The optimization landscape is highly nonconvex. To initialize CMA-ES we first identify promising operating regions through low-dimensional parameter scans. We choose an initial loop duration of $T = 4.6\tau$, with the coherence time defined as the coherence time $T\approx\tau \equiv  (1/\tilde{\Gamma}_2 + 1/\tilde{\Gamma}_1)^{-1}$ [\eqref{decay-rates}] and picking loop radius of $R = 2.3\bar{\Gamma}$, chosen so  that the initial CMT fidelity is above $90\%$.

We search for corrections near the reference pulses, expanding the correction to  the Rabi frequency  and detuning functions in a truncated Fourier basis:
\begin{subequations}
\begin{align}
    \Omega_1(t) &=\Omega_\text{ref}(t)+s(t)\sum_{n}w_n\sin\!\left(\tfrac{n\pi t}{T}\right),\\
       \Delta_1(t) &=\Delta_\text{ref}(t)+s(t)\sum_{n}\overline{w}_n\sin\!\left(\tfrac{n\pi t}{T}\right)
\end{align}
    \label{eq:QOC_expansion}
\end{subequations}
where  $s(t)$ is the smoothing envelope function defined above. We search numerically for the expansion coefficients, $w_n$ and $\overline{w}_n$,  that optimize the performance.

\begin{figure}[b!]
    \centering    \includegraphics[width=1.03\linewidth]{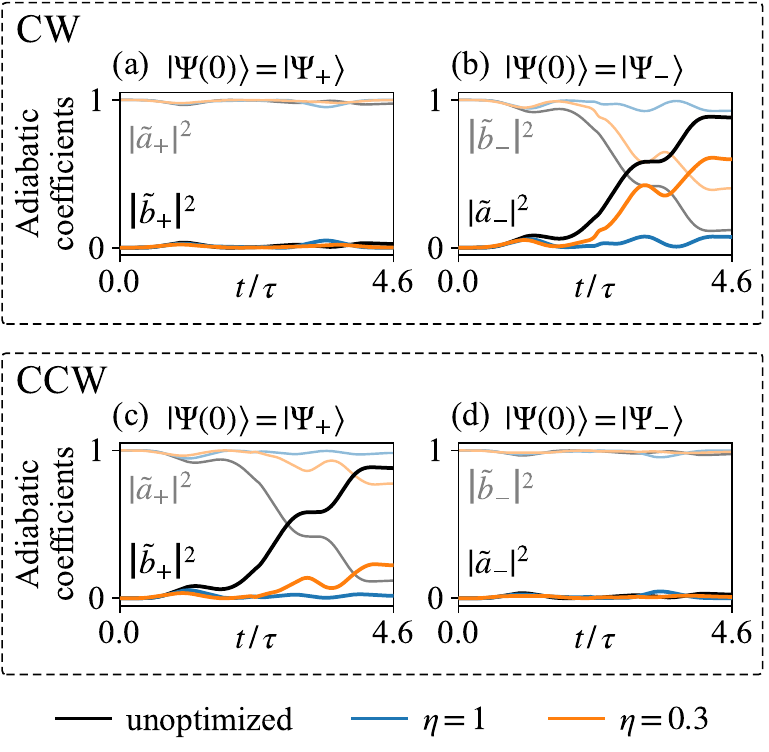}
    \caption{Adiabatic coefficients,  $|\tilde{a}_\pm|^2$ and  $|\tilde{b}_\pm|^2$,  of eigenstates of  $\mathbb{A}_{2\times2}$ for dynamics under unoptimized pulses (black), fidelity-optimized pulses (blue) and adiabatic tracking-optimized pulses (orange) (with optimization weight $\eta$ defined in \eqref{cost}). Top (bottom) plots depict CW (CCW)  cycles.  Left (right) plots correspond to initial state $\ket{\Psi_+}$  ($\ket{\Psi_-}$).  }
    \label{fig:QOC-coeffs}
\end{figure}

\begin{figure*}[t]
\includegraphics[width=\textwidth]{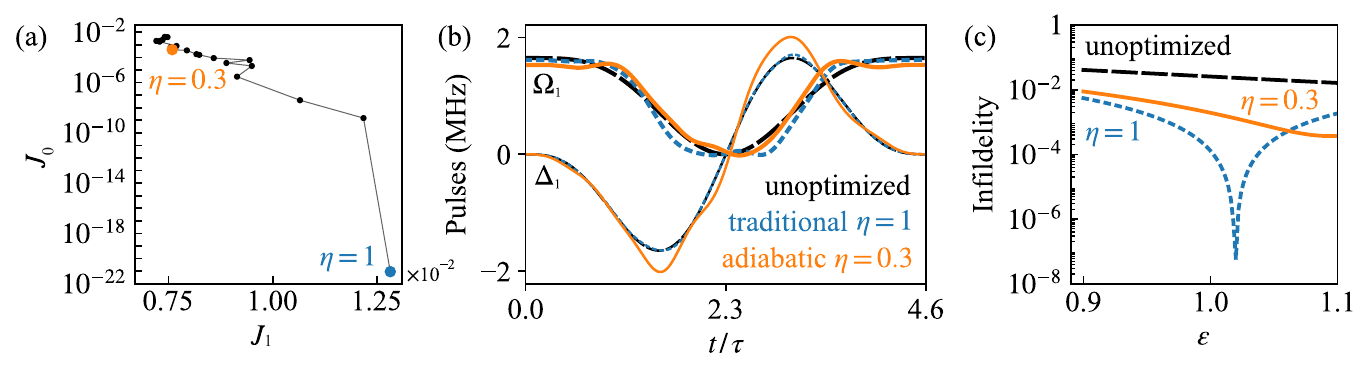}
\caption{(a) Inverted L-curve, used for choosing the optimization weight $\eta$, showing final-time fidelity, $J_0$ versus adiabatic-tracking fidelity $J_1$ [\eqref{cost}].  Different  points correspond to different values of $\eta$, with $J_0\rightarrow0$ as $\eta\rightarrow1$. (b) Pulse shapes, $\Omega_1(t)$ and $\Delta_1(t)$, of the unoptimized (black) and optimized (blue and orange) pulses. (c) TMT infidelity as a function of the Rabi frequency scale factor, $\Omega_1(t)\rightarrow\epsilon\,\Omega_1(t)$, demonstrating the relative  robustness of the pulse obtained with adiabatic QOC (orange).
}
   \label{fig:L-curve}
 \end{figure*}

To find optimal TMT pulses, we need to define  cost functions that quantify the TMT error. We include the possibility of tracking some eigenstates while performing diabatic jumps for other states.  We do so by introducing multi-objective cost function relating to various adiabatic coefficients [$\tilde{a}_\pm$ and $\tilde{b}_\pm$ from \eqref{normalized_coeffs}]. For example, to optimize CMT performance, we seek pulses that minimize the cost function:
\begin{subequations}
\begin{align}
    J_{\mathrm{tot}}&=\eta J_0+(1-\eta)J_1,\\
    J_0 &= |\tilde{b}_{+}(T)|^2, \\
    J_1 &= \frac{1}{T}\int_0^T dt\, |\tilde{b}_{+}(t)|^2.
\end{align}
\label{eq:cost}
\end{subequations}
\hspace{-4pt}Here, $J_0$ is the final-time constraint, which minimizes the population in the undesired mode, $\scriptstyle\ket{{v}_-^R(T)}$ when the system is initialized in $\scriptstyle\ket{{v}_+^R(0)}$.  The cost term $J_1$ is the accumulated diabatic error, which is the integrated population in the undesired mode $\scriptstyle\ket{{v}_-^R(t)}$ along the propagation. 
The parameter $\eta\in[0,1]$ controls the relative weight of the two objectives, $J_0$ and $J_1$. In particular, $\eta=1$ corresponds to the traditional QOC formulation, where only the final-time infidelity $J_0$ is penalized. We choose $\eta$ by sweeping its value and identifying a regime in which both $J_0$ and $J_1$ are small, to balance the metrics of fidelity and robustness following~\cite{turyansky2026pulse}. An example of a  sweep is shown in \figref{L-curve}(a) below.

 Because diabatic error scales inversely with pulse area, before benchmarking optimized and unoptimized pulse performance, we normalize all optimized pulses to match the area of the reference pulse:
\begin{equation}
    \Omega_1(t)\rightarrow \sqrt{\frac{\int_0^T|\Omega_\text{ref}(t)|^2dt}{\int_0^T|\Omega_1(t)|^2dt}}\Omega_1(t).
\label{eq:normalization}
\end{equation}

\subsection{QOC Results}
{\label{sec:QOC-results}}

\figrefbegin{QOC-coeffs} presents  the adiabatic coefficients  while the system's  control   parameters encircle the EP. The unoptimized reference pulses (black curves) result in  CMT. In the CW loop direction, the least-decaying mode, $\ket{\Psi_+}$, is tracked  adiabatically while $\ket{\Psi_-}$ hops. The situation is reversed in the CCW direction. First, we use QOC to minimize only the final state error, $|\tilde{b}_+(T)|^2 $, by setting $\eta = 1$ in the cost function [\eqref{cost}]. The resulting optimized pulses (blue) lead to eigenstate tracking,  where all modes are tracked during the evolution in both the CW and CCW directions. This behavior is similar to that of the STA method presented in the next section,  where the Hamiltonian is engineered to track instantaneous eigenstates non-adiabatically. However, when we include the requirement  that  the least decaying eigenstate will be tracked during the propagation, with $\eta < 1$, we find pulses under which only the least decaying eigenstates are tracked with a high fidelity, but the resulting  pulses are robust to parameter variations, as shown below [\figref{L-curve}(c)].

The value of the adiabatic term, $\eta$,  in the cost function is chosen by evaluating the relative magnitude of the final time, $J_0$  and the adiabatic cost, $J_1$. A typical plot showing the relative magnitude of $J_0$ and $J_1$ for various weight factors $\eta$ is shown in \figref{L-curve}(a). Our approach is motivated by the  method introduced in the context of traditional QOC in~\cite{hansen1992analysis} for choosing the weight factor between final fidelity and input power. The value of $\eta = 0.3$ was chosen as a compromise between optimizing CMT fidelity and adiabatic tracking, where the adiabatic cost  $J_1$ is approximately one order of magnitude smaller than $J_0$. The pulses before and after optimization are shown in \figref{L-curve}(b). By imposing the constraint of adiabatic following, the control pulse is more robust to amplitude variations of the controls. This is evident from \figref{L-curve}(c), where we plot the infidelity, $|\tilde{b}_+(T)|^2$, of the reference and optimized pulses under scaling of the Rabi frequency, $\Omega\rightarrow \epsilon \Omega$ and show that the pulse obtained with adiabatic QOC (orange) achieved  infidelity below $0.01$ over the entire shown parameter range.    In the next section, we present an alternative method for pulse optimization in  TMT.

\section{ Optimization of TMT via  STA  \label{sec:broken-phase}}

In this section, we apply transitionless driving~\cite{Berry_STA} to suppress diabatic errors in TMT. We construct families of parameter loops encircling isolated EPs of $\mathbb{A}_{2\times2}$ [\eqref{H_eff}] and present the corresponding STA Hamiltonians, $H_\text{STA}$, which enforce unit fidelity regardless of protocol duration.

Let us first review  the STA formulation for non-Hermitian systems following \citeasnoun{Luan2022_STA_NH}. Given a time-dependent Hamiltonian, $\mathbb{A}$, one can construct a new Hamiltonian, $H_\text{STA}$,  under which a system initialized in an eigenstate of $\mathbb{A}$ clings to it throughout the dynamics~\cite{Berry_STA}. This requires introducing counter-diabatic driving terms:
\begin{gather}
    H_\mathrm{STA}(t)=\mathbb{A}(t)+\hat{H}_{\mathrm{cd}}(t),
\end{gather}  
with
\begin{equation}
\hat{H}_{\mathrm{cd}}(t) = \sum_{m,n=\pm} 
\tfrac{|\vec{v}^R_m)(\vec{v}^L_m|\partial_t \mathbb{A}|\vec{v}^R_n)(\vec{v}^L_n|}{\lambda_n-\lambda_m}.
\label{eq:transitionless-H1}
\end{equation}
Here, $|\vec{v}^R_{\pm}), (\vec{v}^L_{\pm}|$ and   $\lambda_\pm$  denote right eigenvectors, left eigenvectors and eigenvalues of $\mathbb{A}$ respectively (where explicit time dependence is omitted for brevity). For the effective Hamiltonian in \eqref{H_eff}, the counter-diabatic driving term simplifies to:
\begin{equation}
    \hat{H}_{\mathrm{cd}}(t)=-\tfrac{1}{2}\tfrac{\dot{\Omega}_{1}\Delta_{1}-\Omega_{1}\dot{\Delta}_{1}-i\GB\ts\dot{\Omega}_{1}}{\Omega_{1}^{2}+\left(\Delta_{1}-i\GB\right)^{2}}
    \hat{\sigma}_y,
    \label{eq:H-sta-2level}
\end{equation}
where $\hat{\sigma}_y$ is the Pauli matrix. Details are given in \secref{sup_STA}  [\eqref{STA-implicit}].

Next, we use these results to  construct families of  STA solutions for TMT. 
We require that  the eigenstates of $H_\text{STA}$ coincide with those of $\mathbb{A}$, via setting $H_\text{cd} = 0$ at the start and end of the protocol. Moreover,  $H_\text{cd}$ must be Hermitian, $\hat{H}_{\mathrm{cd}}(t)=\hat{H}_{\mathrm{cd}}^{\dagger}(t)$.  We show in the appendix that these conditions are fulfilled for reference pulses
\begin{align}
   &\Omega_{1}(t)=\sqrt{1+R^2}\bar{\Gamma}+R\bar{\Gamma}\cos(\theta(t))\\
&\Delta_{1}(t)=R\bar{\Gamma}\sin(\theta(t))
\label{eq:STA_basis}
\end{align}
and modified STA control fields 
\begin{align}
        \Omega_{1}^\text{STA}(t)&=\sqrt{1+R^{2}}\mspace{1mu}\GB+R\mspace{1mu}\GB\cos\!\left(\theta(t)\right)+i\tfrac{\dot{\theta}(t)}{2},\nonumber\\
\Delta_{1}^\text{STA}(t)&= R\mspace{1mu}\GB\sin\!\left(\theta(t)\right),
    \label{eq:STA_traj}
\end{align}
where $\theta(t)=2\pi f(t)+\phi$ 
with an initial phase $\phi$, a loop radius parameter $R$, and an arbitrary  parametrization $f(t)$ satisfying the boundary conditions $\dot{f}(0)=\dot{f}(T)=0$, with $f(T)-f(0)$ being  the winding number, i.e., the number of times the EP is encircled during the protocol.   While $t\in(0,T)$ corresponds to CCW loops,  CW encirclement requires the substitution $t\rightarrow T-t$.

\begin{figure}[t]
    \centering
\includegraphics[width=1.03\linewidth]{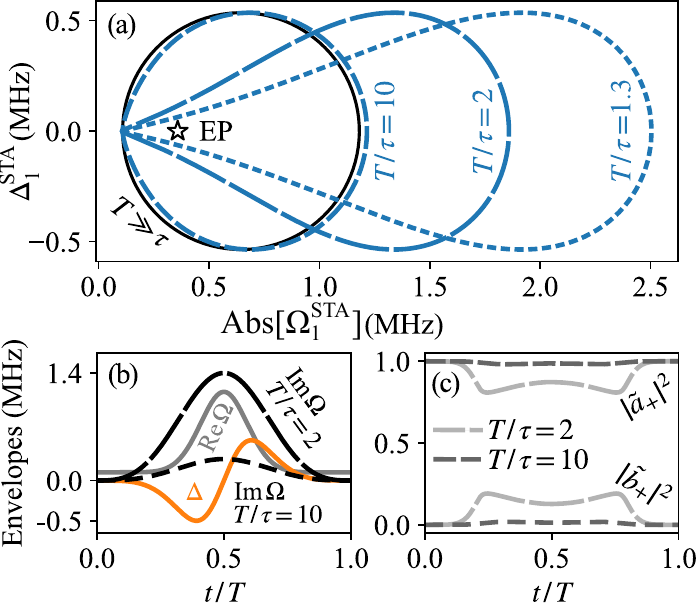}
    \caption{
    (a) 
    Family of STA  cycles [\eqref{STA_traj}]   in the $(\text{Abs}[\Omega_1^\text{STA}],\Delta_1^\text{STA})$ plane
    using the parameterization  $f_{\mathrm{M}}(t)$ [\eqref{STA_f_M}]
    for several durations $T$, with $R=1.5$ and $\phi=\pi$. EP marked by star. 
    (b) Pulse shapes ($\text{Re}[\Omega_1^\text{STA}(t)], \text{Im}[\Omega_1^\text{STA}(t)]$ and $\Delta_1^\text{STA}(t)$) for two representative durations, $T=2\tau$ and $T=10\tau$.
    (c) Adiabatic coefficients  $|\tilde{a}_+|^2$ and $|\tilde{b}_+|^2$ for the  pulses from (b).
    }
    \label{fig:STA_f_M}
\end{figure}

Several choices of parameter families, $f(t)$, are discussed in the appendix, \secref{sta-curves}. Curves corresponding to the parameterization function
\begin{gather}
    f_{\mathrm{M}}(t)= \sin^{2}\!\left(\frac{\pi}{2}\sin^{2}\!\left(\tfrac{\pi t}{2T}\right)\right)
    \label{eq:STA_f_M}
\end{gather}
are shown in \figref{STA_f_M}(a). Setting the initial phase $\phi=\pi$  guarantees that the EP is encircled.   For large durations, $T\gg \tau$, the STA correction term, $i\dot{\theta}/2$,  vanishes, and the parameter trajectory converges to an asymptotic circle of radius $R\mspace{1mu}\GB$ (black curve).
This limiting curve is independent of the choice of $f(t)$.

Three STA solutions for finite protocol durations are shown in  \figref{STA_f_M}(a). As the protocol time decreases, the maximum Rabi frequency $|\Omega_1|$ increases due to increase in the imaginary Rabi frequency $\mathrm{Im}\,\Omega_1$. The pulses are shown in  \figref{STA_f_M}(b). This means that  the required input power to realized the protocol grows. This is a general property of STA solutions.  In  \figref{STA_f_M}(c), we plot the wavefunction  expansion coefficients  in the instantaneous eigenstates of $\hat{H}_\mathrm{STA}(t)$. While the STA pulses make the system adhere to the instantaneous eigenstates of $\mathbb{A}$, the latter coincide with the eigenstates of $\hat{H}_\mathrm{STA}(t)$ only in the limit of  $T\gg\tau$. As evident from the plot,  the expansion coefficients are nearly constant during the evolution, $|\tilde{a}_+(t)|^2\approx|\tilde{b}_+(t)|^2\approx1$, when $T/\tau = 10$.

The STA construction presented in this section is not restricted to EPs in NV centers. More generally, it can be used to optimize TMT in   non-Hermitian effective-Hamiltonian systems with an isolated EPs.  

\section{Discussion}{\label{sec:discussion}}

We developed methods for designing feasible TMT  protocols in Lindbladian systems. Specifically, we explained the formation mechanism of isolated EPs in NV centers, identified pure states for system initialization, and presented two TMT optimization methods using QOC and STA. By accounting for simultaneous adiabatic eigenstate tracking and diabatic jumps, we extend recent Hermitian QOC methods~\cite{turyansky2026pulse} to find efficient, high-fidelity controls of non-Hermitian dynamics. Moreover, we extend recent proposals for CMT in NV centers~\cite{pick2019robust}  by including general TMT behavior. The present optimization techniques are directly applicable to other physical platforms, including superconducting qubits where TMT was recently explored~\cite{naghiloo2019quantum,abbasi2022topological,chen2021quantum,chen2022decoherence}. They can also be used to revisit TMT protocols for NV centers that realize $\mathcal{PT}$-symmetry with the dilation method~\cite{wu2019observation,liu2021dynamically}. From an experimental standpoint, validating these protocols relies on full quantum state tomography, which is well established across modern diamond platforms~\cite{taminiau2014universal}. Furthermore, the selective driving of target transitions assumed in our control model can be readily achieved in practice by applying a static magnetic field along the NV quantization axis to ensure spectral isolation within the ground-state spin triplet. 
The methods presented in this work can be used as building blocks in topological quantum operations in  quantum computation and sensing.

\section{Acknowledgment}

AP acknowledges support from the Israel Science Foundation Grant No. 1484/24.


\bibliographystyle{sn-aps}
\bibliography{EP-optimal-loops}

\newpage\quad
\newpage

\onecolumn
\appendix

\title{\Large \Scale[1.2]{\mbox{Supplementary Material}}}

The supplementary material section contains derivations and technical details that are complementary to the text.  \secref{NV-eigenstates} 
describes how to obtain the matrix Liouvillian operator of the NV center, simplify its eigenvalue spectrum with perturbation theory, and find initial pure states that swap under EP-encircling parameter cycles. Then, \secref{QOC-details} includes details about our optimal control algorithm, including a pseudocode that selects Liovillian eigenstates for tracking and a table listing optimization results. Finally, \secref{STA-appendix} presents the derivation of families of STA solutions, and shows  a numerical example of STA solutions. 

\section{Effective model: Derivation details}{\label{sec:NV-eigenstates}

\subsection{Obtaining the matrix-form Liouvillian matrix $\mathbb{L}$\label{sec:model}}

This section presents the terms of the Liouvillian operator, $\hat{\mathcal{L}}$ from \eqref{Lindblad}. 
The Hamiltonian of the NV center  and driving fields in the rotating frame is
\begin{gather}
\Scale[0.9]{\hat{H} = -\hbar\Delta_1\kb{1}{1} - \hbar(\Delta_1 - \Delta_2)(\kb{-1}{-1} }\nonumber\\
\Scale[0.9]{-\frac{\hbar}{2}\bigl(\Omega_{1}\kb{0}{1}+\Omega_{1}^{\ast}\kb{1}{0}\bigr)
-\frac{\hbar}{2}\bigl(\Omega_{2}\kb{0}{-1}+\Omega_{2}^{\ast}\kb{-1}{0}\bigr),}
\label{eq:NV_H}
\end{gather}
where $\Omega_{i}$ are the Rabi frequencies of the microwave drives while  $\Delta_{i}\equiv\omega_{i}-(E_{i}-E_{0})/\hbar$  are the detunings, with $i = 1,2$, as shown in \figref{Fig1}. The incoherent evolution is described by the sum in~\eqref{Lindblad} which includes the jump operators and rates:
\begin{subequations}
    \begin{align}
\hat{L}_{1,2}&=\ket{\pm1}\!\bra{\pm1}-\ket{0}\!\bra{0} \quad,\quad \Gamma_{1,2}=\gamma^{(\pm)}\\
\hat{L}_{3,4}&=\ket{\pm 1}\!\bra{0}
\quad,\quad \Gamma_{3,4}=\kappa^{(\pm)}_{u}, \\
\hat{L}_{5,6}&=\ket{0}\!\bra{\pm 1}\quad,\quad \Gamma_{5,6}=\kappa^{(\pm)}_{d}.
    \end{align}
    \label{eq:jumps}
\end{subequations}
Here, $\gamma^{(\pm)}$ denotes the dephasing rate of the $\ket{\pm}\bra{\pm}$ states while $\kappa_u^{(\pm)}$ and $\kappa_d^{(\pm)}$ denote upward and downward thermal decay respectively~\cite{breuer2002theory,Kosloff_param_estimation}.   At thermal  equilibrium, the ratio of upward and downward transitions is given by the Boltzmann factor $\kappa^{(\pm)}_{u}/\kappa^{(\pm)}_{d}=\exp{\left(\Delta E_\pm/k_B T\right)}$ where $k_B T$ is the thermal energy and $\Delta E_\pm$ is the energy difference between the ground and excited triplet states. At room temperature ($\approx 300\text{ K}$), the upward and downward  rates are almost equal.

To analyze adiabatic evolution of this system, we need the eigenvalue spectrum of the Lindbladian operator $\hat{\mathcal{L}}$. To this end, it is convenient to represent the density matrix as a vector $\vec{\rho}$ by column-stacking (i.e., placing its columns one underneath the other) and \eqref{Lindblad} is transformed into:
$\frac{d}{dt}\vec{\rho}(t) = \mathbb{L}(t)\,\vec{\rho}(t),$ where 
\begin{gather}
\Scale[0.9]{\mathbb{L} = -\frac{i}{\hbar}\left(\hat{\mathbb{I}}_{N}\otimes\hat{H}-\hat{H}^{T}\otimes\hat{\mathbb{I}}_{N}\right) + \sum_{k}\Gamma_{k}\left[\left(\hat{L}_{k}^{\dagger}\right)^{T}\!\otimes\hat{L}_{k}\right.}\nonumber\\
    \Scale[0.9]{ \left.- \tfrac{1}{2}\left(\hat{\mathbb{I}}_{N}\otimes\left(\hat{L}_{k}^{\dagger}\hat{L}_{k}\right)+\left(\hat{L}_{k}^{\dagger}\hat{L}_{k}\right)^{T}\!\otimes\hat{\mathbb{I}}_{N}\right)\right].}
\label{eq:lindbladian_vec}
\end{gather}
Here,  $\otimes$ is the Kronecker product and $\hat{\mathbb{I}}_{N}$ is the $N\times N$ identity matrix.

\subsection{Identifying EPs in the NV Liouvillian}{\label{sec:NV-EPs}}

Using the matrix representation of the Liouvillian superoperator $\mathbb{L}$ from Eq.~\eqref{lindbladian_vec}, we recast $\mathbb{L}$ into block-matrix form:
\sbox0{$\begin{matrix}1&2\\0&1\end{matrix}$}
\sbox1{$\begin{matrix}1&2&1&1\\1&2&1&1\\1&2&1&1\\1&2&1&1\end{matrix}$}
\begin{gather}
\mathbb{L} =\left(
\begin{array}{c|c|c}
\vphantom{\usebox{0}}\makebox[\wd0][c]{\large \ensuremath{\mathbb{A}_{2\times 2}}} &
\vphantom{\usebox{0}}\makebox[\wd0][c]{\large \ensuremath{0}} &
{\makebox[\wd1][c]{\large \ensuremath{\mathbb{V}}}}
\\
\cline{1-2}
\vphantom{\usebox{0}}\makebox[\wd0][c]{\large \ensuremath{0}} &
\vphantom{\usebox{0}}\makebox[\wd0][c]{\large \ensuremath{\mathbb{A}_{2\times 2}^\ast}} &
\\
\hline
\multicolumn{2}{c|}{\vphantom{\usebox{1}}\makebox[2\wd0][c]{\large \ensuremath{-\mathbb{V}^\dagger}}} &
\vphantom{\usebox{1}}\makebox[\wd1][c]{\large \ensuremath{\mathbb{B}_{5\times 5}}}
\end{array}
\right),
\label{eq:blocks}
\end{gather}
where   $\mathbb{B}$ and $\mathbb{V}$ are   defined as:
\begin{gather}
    \mathbb{B}=\left(\begin{array}{ccccc}
b_{11} & 0 & -\chi & \chi & 0\\
0 & b_{11}^{\ast} & -\chi^{\ast} & \chi^{\ast} & 0\\
\chi^{\ast} & \chi & b_{33} & \kappa_{d}^{(1)} & \kappa_{d}^{(2)}\\
-\chi^{\ast} & -\chi & \kappa_{u}^{(1)} & -\kappa_{d}^{(1)} & 0\\
0 & 0 & \kappa_{u}^{(2)} & 0 & -\kappa_{d}^{(2)}
\end{array}\right)
\label{eq:matrix_sub_B}
\end{gather}
and
\begin{gather}
    \mathbb{V} = \frac{i}{2}\left(\begin{array}{ccccc}
0 & 0 & -\Omega_{2} & 0 & \Omega_{2}\\
0 & -\Omega_{2} & 0 & 0 & 0\\
0 & 0 & \Omega_{2}^{\ast} & 0 & -\Omega_{2}^{\ast}\\
\Omega_{2}^{\ast} & 0 & 0 & 0 & 0
\end{array}\right),
\label{eq:matrix_sub_V}
\end{gather}
where
\begin{gather}
\chi=\frac{i}{2}\ts\Omega_{1}, \\
    b_{11}=-\tilde{\Gamma}_3-i\Delta_1,\\
    b_{33}=-\kappa^{(1)}_{u}-\kappa^{(2)}_{u},
\end{gather}
with
\begin{gather}
    \tilde{\Gamma}_{3}\equiv\frac{1}{2}\left(4\gamma^{(1)}+\gamma^{(2)}+\kappa_{u}^{(1)}+\kappa_{u}^{(2)}+\kappa_{d}^{(1)}\right).
\end{gather}
The operator $\mathbb{A}_{2\times2}$ is written explicitly  in the main text. 

\emph{Bow-tie EP curve:} In the regime considered in this work, which is close to pure dephasing, $\kappa_{u,d}^{(1,2)}\ll\gamma^{(1,2)}$, and for $\Omega_2=0$, the block $\mathbb{B}$ has degenerate second-order EPs along a curve defined by the equation:
\begin{gather}
    \left(x^{2}+y^{2}-\frac{1}{3}\right)^{3}
    +3\left(\frac{x^{2}}{2}-y^{2}-\frac{1}{9}\right)^{2}=0,
\end{gather}
where $x\equiv \left|\Omega_{1}\right|/\tilde{\Gamma}_{3}$ and $y\equiv \Delta_1/\tilde{\Gamma}_{3}$. A line of second-order EPs forms a bowtie-shaped curve in \figref{Fig1} in the main text, with third-order EPs located at its vertices, at  $(x,y)=(\pm \sqrt{8/27}, \pm \sqrt{1/27})$.

\subsection{Simplifying the dynamics in the weak-drive limit: Perturbation theory approach}{\label{sec:perturbation}}

In the main text, we show that the eigenstates and EPs of the Liouvillian matrix $\mathbb{L}$ can be understood in terms of the spectral properties of the block matrices $\mathbb{B}$ and $\mathbb{V}$. While in the main text, we merely state that the results hold for a weak second  driving field, $\Omega_2\ll\Omega_1$, in this appendix, we justify this claim using perturbation theory and derive a formula that quantifies the approximation error. 

Given the block form of the full Lindbladian matrix,
\begin{gather}
    \mathbb{L}_{9\times9}
    =
    \begin{pmatrix}
        \mathbb{O}_{4\times4} & \mathbb{V}\\
        -\mathbb{V}^{\dagger} & \mathbb{B}_{5\times5}
    \end{pmatrix},
\end{gather}
where $\mathbb{O}_{4\times4}=\mathbb{A}_{2\times 2}\oplus\mathbb{A}_{2\times 2}^{\ast}$,
we consider the eigenvalue problem
\begin{gather}
    \mathbb{A}
    \begin{pmatrix}
        \rt{x}\\
        \rt{y}
    \end{pmatrix}
    =
    \lambda
    \begin{pmatrix}
        \rt{x}\\
        \rt{y}
    \end{pmatrix},
\end{gather}
with $\rt{x}\in\mathbb{C}^{4}$ and $\rt{y}\in\mathbb{C}^{5}$.
In the limit of small perturbations, $\Vert \mathbb{V}\Vert\ll\Vert\mathbb{O}_{4\times4}\Vert, \Vert\mathbb{B}_{5\times5}\Vert$ using a proper matrix norm, one can approximate the correction to the dynamics in the subspace of eigenmodes of  $\mathbb{O}_{4\times4}$ due to weak coupling using first order perturbation theory~\cite{motovilov1995removal}
\begin{gather}
   \mathbb{M}_\text{eff} = 
        \mathbb{O}
        +
    \mathbb{V}
    \left(
        \mathbb{B}
        -
        \text{diag}(\lambda_\mathbb{O})
    \right)^{-1}
    \mathbb{V}^{\dagger}.
\end{gather}
where $\text{diag}(\lambda_\mathbb{O})$ is a diagonal matrix of eigenvalues of $\mathbb{O}$. Here, the dimensions of the matrices $\mathbb{O}, \mathbb{B}$ and $\mathbb{V}$ where omitted for ease of notation.

The perturbative regime requires
\begin{gather}
    \Vert \mathbb{V}
    \left(
        \mathbb{B}
        -
        \text{diag}(\lambda_\mathbb{O})
    \right)^{-1}
    \mathbb{V}^{\dagger} \Vert \ll \Vert \mathbb{O} \Vert 
    \label{eq:small_Omega2_condition}
\end{gather}
The left-hand side is
proportional to $|\Omega_{2}|^{2}$ and can be used to verify the validity of approximating the dynamics by neglecting the coupling to the subspace orthogonal to eigenstates of $\mathbb{O}$. 

\subsection{Initialization in pure states}\label{sec:sup_pure_state}


\renewcommand{\theequation}{A\arabic{equation}}
\setcounter{equation}{0}

While eigenstates of the Liouvillian operator may correspond to  density matrices representing pure or mixed states, practical realizations  of CMT require initialization of  the system in  pure states. We wish to initialize the system in a  pure superposition of the NV triplet states, 
\begin{align}
\rho_\text{pure} = \ket{\psi_0}\bra{\psi_0}\quad,\quad
\ket{\psi_0} =\tfrac{\alpha\ket{0}+\beta\ket{1}+\gamma\ket{-1}}{  
\left|\alpha\right|^{2}+\left|\beta\right|^{2}+\left|\gamma\right|^{2}}
\end{align}
whose coherences,  $\rho_{0,-1}$ and $\rho_{1,-1}$ (when arranged as a vector $[\rho_{0,-1},\rho_{1,-1}]$) correspond to the eigenvector $\rt{r_\pm(0)}$ of  $\hat{A}_{2\times2}$~[\eqref{H_eff}]. We denote the entries of $\rt{r_\pm(0)}$ by $r^{(i)}_\pm$ with $i = 1,2$. By writing the density matrix elements of $\rho_\text{pure}$ in terms of complex parameters, $\alpha, \beta, \gamma$, and equating the entries of $\rt{r_\pm(0)}$ with the appropriate off-diagonal  terms we obtain the equations:
\begin{gather}
    \begin{split}
        \tfrac{\alpha\gamma^{\ast}}{\left|\alpha\right|^{2}+\left|\beta\right|^{2}+\left|\gamma\right|^{2}}
        = r^{(1)}_{\pm}(\Omega_1, \Delta_1),\\
        \tfrac{\beta\gamma^{\ast}}{\left|\alpha\right|^{2}+\left|\beta\right|^{2}+\left|\gamma\right|^{2}}
        = r^{(2)}_{\pm}
        (\Omega_1, \Delta_1).
    \end{split}
    \label{eq:initialization-condition}
\end{gather}
Although the left-hand side contains three complex coefficients, $\alpha,\beta\gamma$, the normalization condition  and phase arbitrariness of the wavefunction reduce the number of degrees of freedom by two, resulting in four real equations with four real coefficients. One possible solution is:
\begin{equation}    \ket{\psi_0}=\sqrt{2}\,r_\pm^{(1)}\KET{0}+\sqrt{2}\,r_\pm^{(2)}\ket{1}+\tfrac{1}{\sqrt{2}}\ket{-1}.
\label{eq:initial-state}
\end{equation}
Rewriting \eqref{initial-state} in terms of the control parameters and  decay rates $\GB$, one obtains \eqref{analytical_pure} from the main text. 

\section{Quantum optimal control of TMT: Optimization details}{\label{sec:QOC-details}}

\subsection{Eigentracker Pseudocode }\label{sec:eig_code}

While standard numerical eigensolvers  return eigenvalues and eigenvectors in arbitrary, discontinuous order at each time step $t$, the TMT protocol requires tracking  eigenstates  continuously. The eigentracker algorithm solves this problem and  persistently labels  eigenvectors by maximizing two overlap integrals: the temporal overlap between left eigenvectors,  $\left|\left(\vec{v}_i^L(t+1)^T\vec{v}_j^L(t))\right)\right|$, and the biorthogonal overlap between left and right eigenvectors, $\left\vert{} (v_k^L(t))^T v_j^R(t) \right\vert{}$. 

\begin{algorithm}[H]
\caption{\texttt{eigentracker}: Persistent  labeling of eigenstates for a matrix sequence $\mathbb{L}(0),\dots,\mathbb{L}(T)$}
\begin{algorithmic}[1]
\Statex \hspace*{-18pt}\textbf{Input:} Sequence of matrices $\mathbb{L}(t)$ for $t = 0,\dots,T$
\Statex \hspace*{-18pt}\textbf{Output:} Persistently labeled eigenvalues $\lambda_k(t)$ and corresponding  eigenvectors $\left|\vec{v}_k^{R}(t)\right),\left( \vec{v}_k^{L}(t)\right|$.

\State Compute right and left eigenvectors and eigenvalues  of $\mathbb{L}(0)$
\State Sort eigenvalues, using $\text{Re}[\lambda_k]$ as the primary criterion and $\text{Im}[\lambda_k]$ as secondary.  
\State Sort  eigenvectors accordingly. 
\State Normalize so that $\bigl(\vec{v}_k^L(0)^T\left| \vec{v}_k^R(0)\right)=1$

\For{$t=1,\dots,T-1$}
    \State Compute right and left eigenvectors of $\mathbb{A}(t)$
    \State Match  left eigenvectors at $t$ and $t-1$ by maximal temporal overlap.
    \Statex \hspace{18pt}$\triangleright$ That is, for each $j$, find $i$ that maximizes  $\left|\left(\vec{v}_i^L(t-1)^T\right.\left|\vec{v}_j^L(t))\right)\right|$. 
    \State Pair  right   and  left eigenvectors by maximal biorthogonal overlap
    \Statex \hspace{18pt}$\triangleright$ That is, for each $j$, find $i$ that maximizes $\left\vert{} \left(\vec{v}_j^L(t)^T\right.\left| \vec{v}_i^R(t)\right) \right\vert{}$.
    \State Normalize so that $\bigl(\vec{v}_k^L(t)^T\left| \vec{v}_k^R(t)\right)=1$
\EndFor
\end{algorithmic}
\end{algorithm}

\section{Transitionless driving in TMT: derivation details}\label{sec:STA-appendix}

\subsection{STA Derivation details}\label{sec:sup_STA}

Following \cite{Luan2022_STA_NH}, consider a general non-Hermitian Hamiltonian
\begin{equation}
    H_{0}(t)=\hbar\left(\begin{array}{cc}
h(t) & \Omega(t)\\
g(t) & e(t)
\end{array}\right)
\label{eq:paper_NHH}
\end{equation}
with $h(t),\,\Omega(t),\,g(t),\,e(t)$ complex and time dependent. The associated counter-diabatic term is
\begin{equation}
    H_{1}(t)=\frac{i\hbar}{4C_{1}(t)}\left(\begin{array}{cc}
-B_{1}(t) & A(t)\\
-D(t) & B_{1}(t)
\end{array}\right)
\label{eq:paper_Hcd}
\end{equation}
with
\begin{equation}
    \begin{cases}
A(t)=\dot{\Omega}(t)\left[e(t)-h(t)\right]-\Omega(t)\left[\dot{e}(t)-\dot{h}(t)\right]\\
D(t)=\dot{g}(t)\left[e(t)-h(t)\right]-g(t)\left[\dot{e}(t)-\dot{h}(t)\right]\\
B_{1}(t)=\Omega(t)\dot{g}(t)-\dot{\Omega}(t)g(t)\\
C_{1}(t)=d^{2}(t)+\Omega(t)g(t)\\
d(t)=\frac{1}{2}\left[e(t)-h(t)\right]
\end{cases}.
\end{equation}
For our effective two-level problem in \eqref{H_eff}, the time-dependent non-Hermitian Hamiltonian is
\begin{equation}
    \mathbb{A}_{2\times2}(t)\equiv \frac{1}{2}\left(\begin{array}{cc}
\Delta_{1}(t)-i\GB & -\Omega_{1}(t)\\
-\Omega_{1}^{\ast}(t) & -\Delta_{1}(t)+i\GB
\end{array}\right).
\end{equation}
Identifying \eqref{paper_NHH} with $\mathbb{A}_{2\times2}$ (and setting $\hbar=1$) and substituting into \eqref{paper_Hcd} gives
\begin{equation}
    H_{1}(t)=\frac{1}{2}\frac{1}{\left|\Omega_{1}\right|^{2}+\left(\Delta_{1}-i\GB\right)^{2}}\left(\begin{array}{cc}
-\mathrm{Im}\left(\dot{\Omega}_{1}\Omega_{1}^{\ast}\right) & i\left(\dot{\Omega}_{1}\Delta_{1}-\Omega_{1}\dot{\Delta}_{1}-i\GB\ts\dot{\Omega}_{1}\right)\\
-i\left(\dot{\Omega}_{1}^{\ast}\Delta_{1}-\Omega_{1}^{\ast}\dot{\Delta}_{1}-i\GB\ts\dot{\Omega}_{1}^{\ast}\right) & \mathrm{Im}\left(\dot{\Omega}_{1}\Omega_{1}^{\ast}\right)
\end{array}\right).
\end{equation}
We denote this $H_{1}$ by $\hat{H}_{\mathrm{cd}}$.
A useful simplification, though not mandatory, is to assume the original drive is real, $\Omega_{1}=\Omega_{1}^{\ast}$. Then $\mathrm{Im}\!\left(\dot{\Omega}_{1}\Omega_{1}^{\ast}\right)=0$ and
\begin{equation}
    \hat{H}_{\mathrm{cd}}(t)=\frac{i}{2}\frac{\dot{\Omega}_{1}\Delta_{1}-\Omega_{1}\dot{\Delta}_{1}-i\GB\ts\dot{\Omega}_{1}}{\Omega_{1}^{2}+\left(\Delta_{1}-i\GB\right)^{2}}
    \left(\begin{array}{cc}
        0 & 1\\
-1 & 0
\end{array}\right),
\label{eq:STA-implicit}
\end{equation}
so the total Hamiltonian reads
\begin{equation}
    \hat{H}_\mathrm{tot}(t)=\mathbb{A}_{2\times2}(t)+\hat{H}_{\mathrm{cd}}(t).
\end{equation}
Rather than implementing an auxiliary coupling, one can fold the counter-diabatic correction into the original control $\Omega_1$ by adjusting its envelope and phase. In the spirit of Du \textit{et al.} \cite{Du2016_STA_experimental}, we replace
\begin{equation}
    \Omega_{1}\;\longrightarrow\;\Omega_{1}^{\mathrm{STA}}=\Omega_{1}-i\frac{\dot{\Omega}_{1}\Delta_{1}-\Omega_{1}\dot{\Delta}_{1}-i\GB\ts\dot{\Omega}_{1}}{\Omega_{1}^{2}+\left(\Delta_{1}-i\bar{\Gamma}\right)^{2}}
    \label{eq:omega_STA}
\end{equation}
so that the dynamics tracks the adiabatic manifold of $\hf$.
To realize this absorption in practice we enforce the boundary conditions
\begin{equation}
    \hat{H}_{\mathrm{cd}}(0)=\hat{H}_{\mathrm{cd}}(T)=0,
\end{equation}
such that $\hat{H}_\mathrm{tot}(0)=\hf(0)$ and $\hat{H}_\mathrm{tot}(T)=\hf(T)$,
ensuring the evolution connects the instantaneous eigenstates of $\hf$ at the endpoints. In addition, throughout the protocol the correction must preserve the structure of $\hf(t)$, which in our case requires $\hat{H}_{\mathrm{cd}}(t)=\hat{H}_{\mathrm{cd}}^{\dagger}(t)$. This yields the condition
\begin{equation}
    \left[\Omega_{1}^{\ast}+i\frac{\dot{\Omega}_{1}\Delta_{1}-\Omega_{1}\dot{\Delta}_{1}-i\GB\ts\dot{\Omega}_{1}}{\Omega_{1}^{2}+\left(\Delta_{1}-i\bar{\Gamma}\right)^{2}}\right]\overset{!}{=}\left[\Omega_{1}-i\frac{\dot{\Omega}_{1}\Delta_{1}-\Omega_{1}\dot{\Delta}_{1}-i\GB\ts\dot{\Omega}_{1}}{\Omega_{1}^{2}+\left(\Delta_{1}-i\bar{\Gamma}\right)^{2}}\right]^{\ast}
\end{equation}
or equivalently
\begin{equation}
    \mathrm{Im}\sog{\frac{\dot{\Omega}_{1}\Delta_{1}-\Omega_{1}\dot{\Delta}_{1}-i\GB\ts\dot{\Omega}_{1}}{\Omega_{1}^{2}+\left(\Delta_{1}-i\bar{\Gamma}\right)^{2}}}\overset{!}{=}0.
\end{equation}
Expanding this relation gives the differential constraint
\begin{equation}
    \frac{d\!\left(\Delta_{1}^{2}\right)\!/dt}{d\Omega_{1}/dt}=\frac{\partial\!\left(\Delta_{1}^{2}\right)}{\partial\Omega_{1}}=\frac{\Delta_{1}^{2}+\bar{\Gamma}^{2}-\Omega_{1}^{2}}{\Omega_{1}}.
\end{equation}

One route is to solve the exact ODE via a potential function. Instead, we use the polynomial ansatz $\Delta_{1}^{2}=a\Omega_{1}^{2}+2b\bar{\Gamma}\Omega_{1}+c\bar{\Gamma}^{2}$, which implies
\begin{equation}
    2a\Omega_{1}+2b\bar{\Gamma}=\left(a-1\right)\Omega_{1}+2b\bar{\Gamma}+\left(c+1\right)\frac{\bar{\Gamma}^{2}}{\Omega_{1}},
\end{equation}
and fixing coefficients by order comparison gives $a=-1$, $c=-1$, with $b$ free. Writing $b=\sqrt{1+R^2}$ and taking $R>0$ to keep the fields real, we obtain the circle
\begin{equation}
    \left(\Omega_{1}-\sqrt{1+R^2}\ts\GB\right)^{2}+\Delta_{1}^{2}=(R\ts\GB)^2
    \label{eq:app_circle_STA}
\end{equation}
which specifies the family of admissible adiabatic loops that permit absorption of the counter-diabatic term. Thus the bare controls must be parametrised as
\begin{equation}
    \begin{cases}
\Omega_{1}(t)/\bar{\Gamma}=\sqrt{1+R^2}+R\cos\left(2\pi f(t)+\phi\right)\\
\Delta_{1}(t)/\bar{\Gamma}=R\sin\left(2\pi f(t)+\phi\right)
\end{cases}
\label{eq:app:STA_basis}
\end{equation}
where $f(t)$ sets the time parametrization along the loop.

Substituting \eqref{app:STA_basis} into \eqref{omega_STA} gives
\begin{equation}
    \begin{split}
        \frac{\dot{\Omega}_{1}\Delta_{1}-\Omega_{1}\dot{\Delta}_{1}-i\GB\ts\dot{\Omega}_{1}}{\Omega_{1}^{2}+\left(\Delta_{1}-i\bar{\Gamma}\right)^{2}}=&\cdots\\
        =&\frac{R+\sqrt{1+R^2}\cos\left(2\pi f+\phi\right)-i\sin\left(2\pi f+\phi\right)}{R+\sqrt{1+R^2}\cos\left(2\pi f+\phi\right)-i\sin\left(2\pi f+\phi\right)}\cdot\frac{-2\pi\dot{f}}{2}\\
        =&-\pi\dot{f}
    \end{split}
\end{equation}
so the STA controls appearing  in the main text [\eqref{H-sta-2level}].

This construction shows that within the circular family \eqref{app_circle_STA}, the counter-diabatic correction is exactly absorbable into the complex envelope of the original drive, provided the endpoint and Hermiticity constraints are met. The phase-rate term $i\pi\dot{f}(t)$ is the minimal modification required to cancel diabatic transitions along the loop, compared to the fields derived in \eqref{app:STA_basis}.

A general polynomial parametrization for the STA trajectory can be written as
\begin{gather}
\begin{split}
f(t)=&
\;\frac{1}{2}+\beta u
-\left[
8\beta-10+8A\!\left(\frac{1}{4}\right)-A'\!\left(\frac{1}{4}\right)
\right]u^{3} \\
&+\left[
16\beta-24+16A\!\left(\frac{1}{4}\right)-4A'\!\left(\frac{1}{4}\right)
\right]u^{5}
+uA\!\left(u^{2}\right),
\end{split}
\end{gather}
where
\begin{gather}
u=\frac{t}{T}-\frac{1}{2},
\qquad
A(z)=\sum_{n=3}^{N}a_{n}z^{n}.
\end{gather}
Here, $A(z)$ is the generating function for the higher-order free coefficients
$a_{n\geq 3}$, while $\beta$ directly fixes the midpoint slope,
\begin{gather}
\left.\frac{df}{du}\right|_{u=0}=\beta,
\qquad
\left.\frac{df}{dt}\right|_{t=T/2}=\frac{\beta}{T}.
\end{gather}
This parametrization satisfies the boundary conditions required for the
counterdiabatic Hamiltonian to vanish at the beginning and end of the protocol,
$\hat{H}_{\mathrm{cd}}(0)=\hat{H}_{\mathrm{cd}}(T)=0$.

\subsection{Additional families of STA curves}\label{sec:sta-curves}

Let us consider another example, using a parametrization different from that of \eqref{STA_f_M}:
\begin{gather}
    f_{\mathrm{IP}}(t)=\tfrac{n}{2}\left[1-\cos^{5}\!\left(\tfrac{\pi t}{T}\right)\right].
\end{gather}
Here, $\mathrm{IP}$ stands for inflection point. The resulting trajectory is shown in \figref{STA_f_IP}.

\begin{figure}[H]
    \centering
    \includegraphics[width=0.5\linewidth]{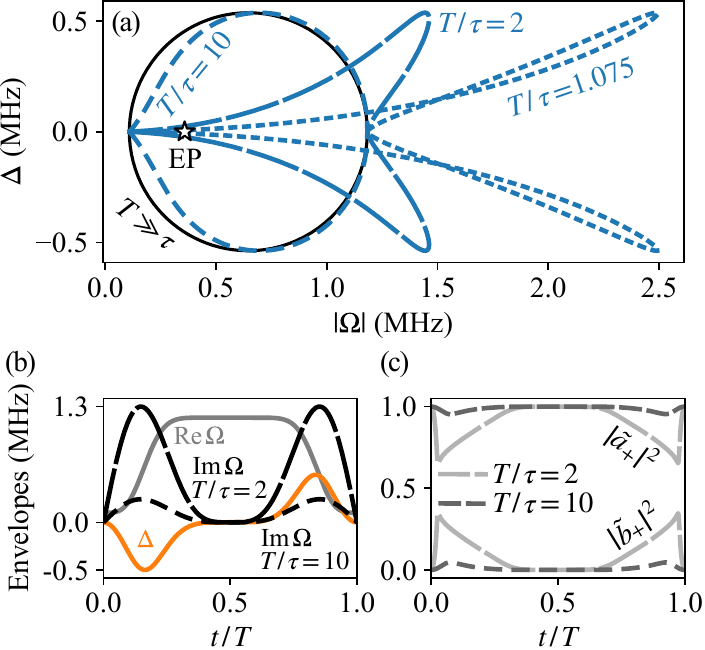}
    \caption{STA dynamics and trajectories for the inflection-point parametrization $f_{\mathrm{IP}}(t)$.
    (a) Parameter-space loops in the $(|\Omega|,\Delta)$ plane for several durations $T$, with $R=1.5$ and $\phi=\pi$, shown relative to the EP (star). In the adiabatic limit $T\gg\tau$, the loops approach the asymptotic circular trajectory (solid black), while for shorter durations they become deformed.
    (b) Time-domain STA pulses for two representative durations, $T=2\tau$ and $T=10\tau$.
    (c) Corresponding fidelity and infidelity for these two protocol durations.
    }
    \label{fig:STA_f_IP}
\end{figure}

\end{document}